\documentclass[aps,pra,twocolumn,superscriptaddress,longbibliography,nofootinbib,showkeys,floatfix]{revtex4-2}
\usepackage[T1]{fontenc}
\usepackage[utf8]{inputenc}
\usepackage{amsmath,amssymb,bm}
\usepackage{graphicx}
\usepackage{booktabs}
\usepackage{xcolor}
\usepackage[colorlinks=true,allcolors=blue]{hyperref}
\newcommand{\E}{\mathbb E}
\newcommand{\Tr}{\operatorname{Tr}}
\newcommand{\Haar}{\mathrm H}
\newcommand{\ket}[1]{|#1\rangle}
\newcommand{\bra}[1]{\langle#1|}
\newcommand{\norm}[1]{\lVert#1\rVert}

\begin{document}

\title{Unitary designs in quantum computing: applications, constructions, and certification}

\author{Le Bin Ho}
\email{Correspondence: ho.bin.le.e3@tohoku.ac.jp}
\affiliation{Frontier Research Institute for Interdisciplinary Sciences,
Tohoku University, Sendai 980-8578, Japan}
\affiliation{Department of Applied Physics,
Graduate School of Engineering, Tohoku University,
Sendai 980-8579, Japan}

\begin{abstract}
Unitary designs provide a practical alternative to Haar-random unitaries by reproducing their statistical moments. This review connects the mathematical theory of unitary designs to practical quantum computing tasks, with an emphasis on selecting suitable design orders and understanding their limitations. Using analytical and numerical examples, we identify the design orders required for different tasks and explain why matching average values does not always reproduce their variances. We also discuss the connection between unitary designs and barren plateaus in variational quantum algorithms. Finally, we compare methods for constructing and certifying unitary designs, with attention to circuit depth, noise, and measurement errors. The review aims to help readers understand when unitary designs are useful and which designs are suitable for practical applications.
\end{abstract}


\maketitle

\section{Introduction}\label{sec:intro}

Random unitary operations play an important role in quantum information. They support gate characterization and randomized measurements and provide statistical descriptions of quantum dynamics \cite{Dankert2009,HKP2020,Roberts2017}. The Haar measure gives a uniform reference for these operations through its invariance under multiplication by fixed unitaries \cite{Mele2024}. However, the cost for operating a generic
Haar-random operation increases with system size. Many applications need only a few averages over this distribution, so reproducing its full randomness is unnecessary.

Unitary designs provide a practical way to reproduce these averages.
A unitary $t$-design is an ensemble whose averages match those of
the Haar distribution for products containing up to $t$ unitary
matrix entries and $t$ complex-conjugate entries
\cite{Gross2007,Dankert2009}.
This property makes unitary designs useful for several quantum tasks.
For example, unitary 2-designs are sufficient for average gate
fidelity estimation, while randomized measurement protocols use
moment identities to estimate observables from measurement outcomes
\cite{Dankert2009,HKP2020}.
In quantum dynamics, unitary designs also provide a framework
for studying operator correlations and scrambling \cite{Roberts2017}.
In quantum communication, approximate unitary 2-designs
provide alternatives to Haar-random unitaries in
decoupling protocols \cite{Szehr2013}.
In quantum cryptography, approximate state randomization
supports private quantum channels and quantum data
hiding \cite{Hayden2004}, while approximate unitary
designs provide constructions for quantum encryption
\cite{Lancien2020}.

The required design order depends on the quantity being estimated. Matching the average of a quantity does not guarantee agreement in its variance, which involves higher moments. This distinction is important for classical-shadow estimators and subsystem purity. Randomness can also make quantum optimization more difficult. For example, under suitable assumptions, global unitary
2-designs lead to gradient variances that decrease
exponentially with the number of qubits, a phenomenon
known as a barren plateau \cite{McClean2018,Holmes2022}.
Subsequent studies have identified
additional factors contributing to barren plateaus,
including cost-function locality, circuit architecture,
entanglement, and noise
\cite{Cerezo2021,Marrero2021,Wang2021}.
Recent work has also established connections between
gradient concentration and the dynamical Lie algebra
of parameterized quantum circuits \cite{Ragone2024}.
Thus, stronger randomness is not always more useful,
and the appropriate design depends on the task.

Constructing unitary designs also requires balancing accuracy and circuit resources. The multiqubit Clifford group forms an exact unitary 3-design, while local random circuits can approximate designs of higher orders \cite{Webb2016,Zhu2017,BHH2016,Haferkamp2022}. Structured constructions can further reduce circuit depth by combining random operations on overlapping regions \cite{Schuster2024}. However, different constructions provide different approximation guarantees. Frame potentials offer a mathematical criterion for exact designs, but estimating them from finite samples and relating them to operational errors introduce additional challenges \cite{Gross2007,Roberts2017,Kliesch2021}.

Previous tutorials have introduced Haar integration, unitary
designs, and their mathematical foundations, together with
applications to quantum information \cite{Mele2024}.
This review takes a complementary approach by focusing on
the design orders required for specific quantum tasks.
Using examples from gate fidelity estimation, classical
shadows, subsystem purity,
scrambling, and variational optimization, we explain why
reproducing mean values can require different moments from
reproducing their variances.
We also distinguish agreement in selected quantities from
agreement with the full Haar moment channel.
Finally, we connect these mathematical requirements to
practical design constructions, approximation errors,
circuit depth, and measurement noise.
Our goal is to help readers select and evaluate unitary
designs for different applications in quantum computing.

The paper is organized as follows.
Section~\ref{sec:framework} introduces unitary designs
and their moment properties.
Section~\ref{sec:tutorial} discusses average gate fidelity
and experimental errors.
Section~\ref{sec:tasks} covers randomized measurements
and quantum tomography.
Section~\ref{sec:dynamics} examines subsystem purity, scrambling, and
variational optimization.
Section~\ref{sec:construction} discusses construction
methods, approximation guarantees, certification, 
and practical guidelines for selecting unitary designs.
Finally, Sec.~\ref{sec:conclusion} presents the conclusions.

\section{Unitary designs}\label{sec:framework}

A unitary design is an ensemble of unitary operations that reproduces certain averages of Haar-random operations. Instead of sampling from the full unitary group, we can use a unitary design to obtain the same averages for quantities of interest. In particular, a unitary $t$-design is sufficient when these quantities depend only on moments up to order $t$.

\subsection{Twirling channels}

Consider a quantum system with Hilbert space $\mathcal H\simeq\mathbb C^d$, where $d$ is its dimension. The unitary group $\mathrm{U}(d)$ contains all operators $U$ satisfying $U^\dagger U=UU^\dagger=I$. For a probability measure $\mu$ on $\mathrm{U}(d)$, the $t$-copy twirling channel is defined as
\begin{equation}
 \Phi_\mu^{(t)}(X)
 =\E_{U\sim\mu}\left[
 U^{\otimes t}X(U^\dagger)^{\otimes t}
 \right],
 \label{eq:twirl}
\end{equation}
where $X$ is an operator on $\mathcal H^{\otimes t}$ and $\E_{U\sim\mu}$ denotes the average over unitaries sampled from $\mu$. In simple terms, twirling applies the same randomly chosen unitary to $t$ copies of a system and averages the resulting operators. For example, applying $U$ to two copies of a state $\rho$ gives $(U\rho U^\dagger)^{\otimes 2}$. Averaging over $U$ then gives the second moment of the transformed state.

An important case is Haar twirling, where $\mu=\Haar$ is the Haar probability measure on $\mathrm{U}(d)$. This measure is invariant under multiplication by any fixed unitary $V$, meaning that $U$, $UV$, and $VU$ have the same distribution when $U\sim\Haar$. An ensemble $\mu$ is called an exact unitary $t$-design if its twirling channel agrees with Haar twirling:
\begin{equation}
 \Phi_\mu^{(t)}(X)=\Phi_\Haar^{(t)}(X)
 \label{eq:design-definition}
\end{equation}
for every operator $X$ on $\mathcal H^{\otimes t}$. Thus, a unitary $t$-design produces the same averaged results as Haar-random unitaries for any $t$-copy input.
For example, when $t=1$, Haar twirling gives $\Phi_\Haar^{(1)}(X)=\Tr(X)I/d$. Thus, a unitary 1-design transforms any quantum state into the maximally mixed state $I/d$ after averaging. 

The same information can be expressed through the moment operator
\begin{equation}
 M_\mu^{(t)}
 =\E_{U\sim\mu}\left[
 U^{\otimes t}\otimes\overline U^{\otimes t}
 \right],
 \label{eq:moment}
\end{equation}
where $\overline U$ denotes the complex conjugate of $U$ in a fixed basis. This operator provides a matrix representation of the twirling channel, up to a rearrangement of tensor factors. For the Haar measure, the moment operator is a projector onto
the subspace that remains unchanged under all operators
$U^{\otimes t}\otimes\overline U^{\otimes t}$.
By Schur--Weyl duality, this subspace is spanned by
vectorized permutation operators \cite{Kliesch2021}.
Its dimension is at most $t!$, since some permutation
operators become linearly dependent when $d<t$.

Finally, a unitary $t$-design can generate a state $t$-design by applying its unitaries to a fixed pure state. However, the converse is not generally true. Reproducing Haar averages for one input state does not guarantee the same averages for arbitrary inputs. This distinction is important when using unitary and state designs in quantum computing protocols \cite{Webb2016,Zhu2017,ZhuClifford4}.

\begin{figure*}[t]
\centering
\includegraphics[width=\linewidth]{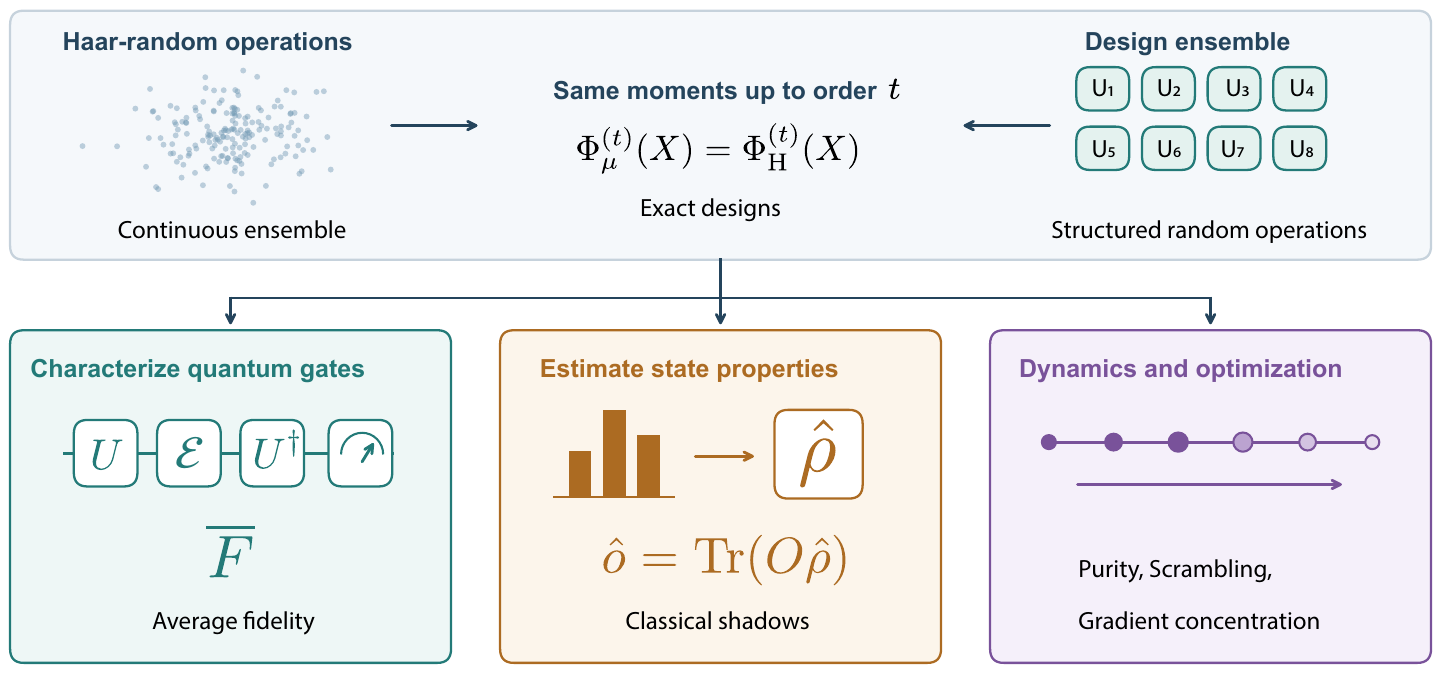}
\caption{Overview of unitary designs and their applications in quantum computing. Unitary designs reproduce Haar moments up to a specified order, supporting gate fidelity estimation, classical shadows, and the study of quantum dynamics and optimization.}
\label{fig:principle}
\end{figure*}

\subsection{Design orders}

For a finite ensemble $\{(p_j,U_j)\}$, the average in Eq.~\eqref{eq:twirl} becomes
$\sum_j p_j U_j^{\otimes t}X(U_j^\dagger)^{\otimes t}$,
where $p_j\geq 0$ and $\sum_j p_j=1$. The probabilities $p_j$ can be different for each unitary. An exact design reproduces Haar averages, while an approximate design allows controlled errors, as discussed in Sec.~\ref{sec:construction}.

The design order provides a sufficient condition for reproducing a given Haar average. A quantity containing at most $t$ factors of $U$ and $t$ factors of $\overline U$ is reproduced by a unitary $t$-design. However, special states, symmetries, or measurement protocols can require fewer moments. For example, a state 2-design is sufficient for average gate fidelity, while a unitary 2-design also reproduces the full second-order twirling channel. Squaring an estimator or including measurement probabilities can increase the required order. Table~\ref{tab:tasks} summarizes sufficient design orders for the applications considered in this review.

Unitary designs have several applications in quantum computing.
They simplify average gate fidelity calculations in device
characterization (Sec.~\ref{sec:tutorial}), support state
estimation through randomized measurements (Sec.~\ref{sec:tasks}),
and provide reference values for subsystem purity, scrambling, and gradient
concentration in quantum dynamics and optimization
(Sec.~\ref{sec:dynamics}).
Figure~\ref{fig:principle} summarizes the connection between
Haar moment matching and quantum applications.

\begin{table*}[t]
\centering\small
\caption{Sufficient unitary design orders for selected applications
in quantum computing. Lower orders or state designs may suffice
under additional assumptions.}
\label{tab:tasks}
\setlength{\tabcolsep}{6pt}
\begin{tabular}{@{}p{.385\linewidth}cp{.455\linewidth}@{}}
\toprule
Quantity or application & Design order & Conditions \\
\midrule
Mean expectation value $\Tr(AU\rho U^\dagger)$
& 1 & Fixed state $\rho$ and observable $A$ \\
Variance of the expectation value
& 2 & Includes the squared expectation value \\
Average gate fidelity
& 2 & A state 2-design also suffices \\
Average of a unitary-conjugated channel
& 2 & Fixed quantum channel; unitary channel twirl \\
Mean subsystem purity
& 2 & Fixed bipartite input state \\
Variance of subsystem purity
& 4 & Fixed bipartite input state \\
Global classical-shadow measurement channel
& 2 & Random unitary and computational-basis measurement \\
Variance of a global classical-shadow estimator
& 3 & Fixed linear reconstruction map \\
Input ensemble for quantum process tomography
& 2
& Informationally complete input states;
output-state tomography required \\
Mean four-point OTOC
& 2 & Fixed probe operators \\
\bottomrule
\end{tabular}
\end{table*}

\section{Device characterization and average gate fidelity}\label{sec:tutorial}

The first application is to evaluate the performance of a quantum operation over different input states. Although Haar averaging provides a benchmark independent of the input state, experiments can use only a finite number of settings. Unitary and state designs allow us to reproduce these averages using finite ensembles. We first illustrate this idea geometrically and then apply it to a noisy quantum channel.

\subsection{Reproducing continuous averages with finite points}

A finite set of points can reproduce a continuous average. Consider a vector $\bm r=(x,y,z)$ uniformly distributed on the unit sphere. By rotational symmetry, its first and second moments satisfy
\begin{equation}
 \E_{\rm sph}[\bm r]=0,\quad
 \E_{\rm sph}[r_a r_b]=\frac{\delta_{ab}}{3}.
 \label{eq:sphere-moments}
\end{equation}
These moments determine the average of any quadratic polynomial $q(\bm r)=c+\bm a\cdot\bm r+\bm r^{\mathsf T}B\bm r$:
\begin{equation}
 \E_{\rm sph}[q]=c+\frac{\Tr(B)}{3}.
 \label{eq:quadratic-average}
\end{equation}
For example, $q=2z^2+xy-z$ has an average of $2/3$, which can be obtained without integrating over the sphere.

\begin{figure}[t]
\centering
\includegraphics[width=\linewidth]{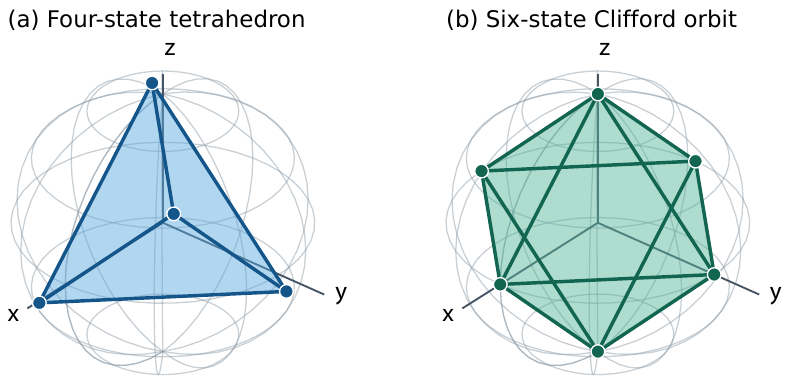}
\caption{Qubit states on the Bloch sphere. (a) Four tetrahedral states reproduce the first and second moments of the uniform spherical distribution. (b) Applying single-qubit Clifford operations to $\ket0$ generates six states along the octahedral directions, each occurring with equal probability.}
\label{fig:tutorial}
\end{figure}

Interestingly, the same average can be obtained using only four points:
\begin{equation}
 \mathcal T=\frac{1}{\sqrt3}
 \{(1,1,1),(1,-1,-1),(-1,1,-1),(-1,-1,1)\}.
 \label{eq:tetrahedron}
\end{equation}
These points form a regular tetrahedron with zero mean and second-moment matrix $I_3/3$. Thus, their equal-weight average reproduces the spherical average of any quadratic polynomial. For example, $\frac14\sum_{\bm r\in\mathcal T}q(\bm r)=2/3$, as shown in Fig.~\ref{fig:tutorial}(a). These four points form a \emph{spherical 2-design}.

However, this agreement is not guaranteed for higher-order polynomials. For example, the tetrahedral average of $q = xyz$ is $1/(3\sqrt3)$, while the spherical average is zero. Thus, a spherical 2-design reproduces all averages
up to second order, but this property does not
guarantee agreement at higher orders. This illustrates the basic principle of quantum designs \cite{DiMatteo2021}.

\subsection{From Bloch vectors to unitary operations}

A pure qubit state can be represented by its Bloch vector $\bm r$ as
\begin{equation}
 \rho_{\bm r}=\frac12(I+\bm r\cdot\bm\sigma),
 \quad |\bm r|=1,
 \label{eq:bloch-tutorial}
\end{equation}
where $\bm\sigma=(X,Y,Z)$ are the Pauli operators. Uniform sampling on the Bloch sphere is equivalent to Haar sampling of pure qubit states. The four tetrahedral points reproduce the first two spherical moments, so their corresponding states form a \emph{complex projective 2-design}. However, this property applies only to state averages. It does not establish that the rotations mapping $\ket0$ to these states form a unitary 2-design, which must reproduce Haar averages for arbitrary inputs \cite{Mele2024}.

A useful example of a unitary design is the single-qubit Clifford group, generated by the Hadamard and phase gates:
\begin{equation}
 H=\frac1{\sqrt2}
 \begin{pmatrix}1&1\\1&-1\end{pmatrix},
 \quad
 S=\begin{pmatrix}1&0\\0&i\end{pmatrix}.
\end{equation}
This group contains 24 distinct operations up to global phase and maps Pauli operators to Pauli operators, up to sign, under conjugation. Applying these operations uniformly to $\ket0$ produces the six eigenstates of $X$, $Y$, and $Z$ with equal probability. Their Bloch vectors form an octahedron,
$\mathcal O=\{\pm\bm e_x,\pm\bm e_y,\pm\bm e_z\}$,
as shown in Fig.~\ref{fig:tutorial}(b).

These six Bloch vectors reproduce spherical moments up to third order and form a \emph{spherical 3-design}. The full single-qubit Clifford group is also a unitary 3-design, reproducing Haar moments for arbitrary inputs up to third order \cite{Webb2016,Zhu2017}.

\subsection{A complete example: average fidelity under amplitude damping}

Consider a quantum channel $\Lambda$ implementing a target unitary $V$. Its error channel is defined as $\mathcal E(\rho)=V^\dagger\Lambda(\rho)V$. For a pure input state $\rho_\psi=\ket\psi\bra\psi$, the fidelity and its Haar average are
\begin{equation}
 f(\psi)=\bra\psi\mathcal E(\rho_\psi)\ket\psi,
 \quad \overline F=\int d\psi\,f(\psi).
 \label{eq:tutorial-fidelity}
\end{equation}
Here, the fidelity is defined as the squared overlap with the target state. Taking its square root changes its dependence on the input state and may require a different averaging method.

As an example, consider an amplitude-damping channel with damping probability $0\leq\gamma\leq1$. Its Kraus operators are
\begin{equation}
 K_0=\begin{pmatrix}1&0\\0&\sqrt{1-\gamma}\end{pmatrix},
 \quad
 K_1=\begin{pmatrix}0&\sqrt\gamma\\0&0\end{pmatrix}.
\end{equation}
For an input Bloch vector $\bm r=(x,y,z)$, the output is~\cite{NielsenChuang2010}
\begin{equation}
 \bm r'=\Big(\sqrt{1-\gamma}\,x,
 \sqrt{1-\gamma}\,y,(1-\gamma)z+\gamma\Big).
\end{equation}
For a pure input state with Bloch vector $\bm r$, the fidelity is
\begin{equation*}
\begin{split}
 f(\bm r)&=\frac{1+\bm r\cdot\bm r'}{2}\\
 &=\frac12\left[1+\sqrt{1-\gamma}(x^2+y^2)+(1-\gamma)z^2+\gamma z\right].
\end{split}
\end{equation*}
For uniform sampling on the Bloch sphere, Eq.~\eqref{eq:sphere-moments} gives $\E_{\rm sph}[z]=0$ and $\E_{\rm sph}[x^2]=\E_{\rm sph}[y^2]=\E_{\rm sph}[z^2]=1/3$. Substituting these moments gives
\begin{equation}
 \overline F
 =\frac12\left[1+\frac{2\sqrt{1-\gamma}}{3}+\frac{1-\gamma}{3}\right]
 =\frac{4-\gamma+2\sqrt{1-\gamma}}{6}.
 \label{eq:ad-average}
\end{equation}

\begin{figure*}[t]
\centering
\includegraphics[width=0.85\linewidth]{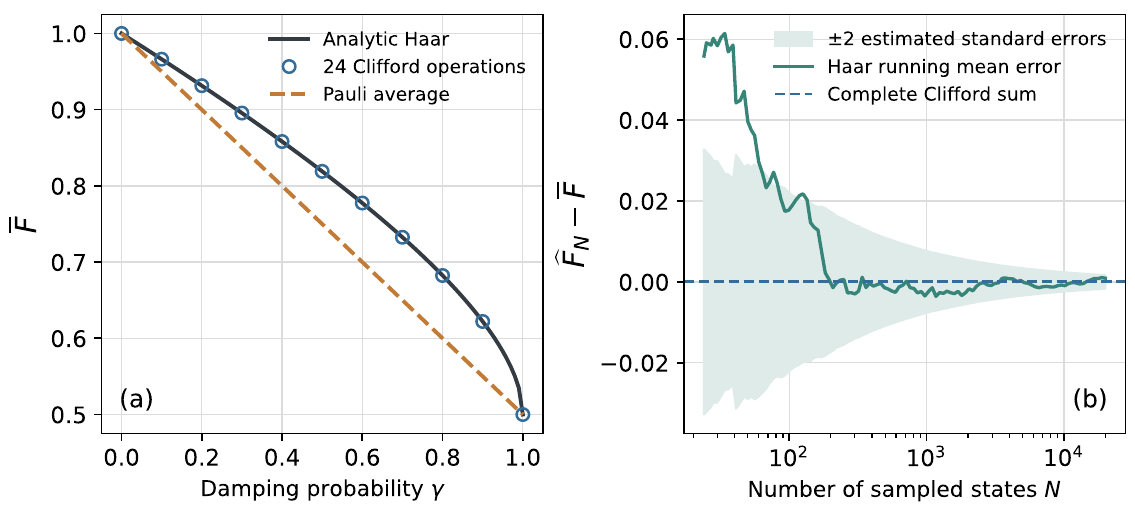}
\caption{Average gate fidelity under amplitude damping. (a) The complete Clifford average reproduces the analytic Haar result, while the Pauli average gives a different value. (b) Haar Monte Carlo error at $\gamma=0.4$ for $20{,}000$ randomly sampled pure states. The shaded region shows twice the estimated standard error, while the complete Clifford average has zero error. Both panels use squared-overlap fidelity and ideal numerical expectation values.}
\label{fig:tutorial-fidelity}
\end{figure*}

Since the fidelity is quadratic in the Bloch coordinates, both tetrahedral and octahedral state designs reproduce this average exactly. The same result follows by averaging over all 24 single-qubit Clifford operations applied to $\ket0$. In contrast, Pauli operations generate only the two poles of the Bloch sphere, giving $1-\gamma/2$, which differs from the Haar average [Fig.~\ref{fig:tutorial-fidelity}(a)].

This approach applies to any fixed quantum channel. The fidelity $f(\rho_\psi)=\Tr\big[\rho_\psi\mathcal E(\rho_\psi)\big]$ depends only on the second moment of $\rho_\psi$. Thus, a projective state 2-design is sufficient to calculate the average fidelity. A unitary 2-design also reproduces this average and supports more general tasks involving arbitrary inputs and channel twirling \cite{Dankert2009,Nielsen2002}.

Figure~\ref{fig:tutorial-fidelity}(b) compares finite-design averaging with Haar Monte Carlo sampling. For $N$ independent Haar-random pure states $\rho_i$, the Monte Carlo estimate is
\begin{equation}
 \widehat F_N=\frac{1}{N}\sum_{i=1}^N f(\rho_i).
 \label{eq:tutorial-mc-fidelity}
\end{equation}
The figure shows the error $\widehat F_N-\overline F$, where $\overline F$ is the exact Haar average from Eq.~\eqref{eq:ad-average}. The Monte Carlo error fluctuates around zero, while the complete Clifford average agrees with the exact result up to numerical precision. In experiments, each fidelity still requires repeated measurements. Thus, design averaging removes the error from random input sampling, but cannot remove the statistical error from finite measurement shots.

\subsection{The second Haar twirl and general channel fidelity}

The previous example shows that second moments are sufficient to calculate average gate fidelity. We now extend this result to arbitrary dimensions using Haar twirling. The same approach applies to quantum state properties
and randomized measurements.

For $t=2$, Haar twirling projects any operator $X$ onto the space spanned by the identity $I_{d^2}$ and the swap operator $W$, defined by $W\ket a\ket b=\ket b\ket a$. The resulting operator has the form $\Phi_\Haar^{(2)}(X)=\alpha I_{d^2}+\beta W$. Since twirling preserves $\Tr(X)$ and $\Tr(WX)$, these two quantities determine the coefficients $\alpha$ and $\beta$. For $d\geq2$, we obtain
\begin{equation}
\begin{split}
 \Phi_\Haar^{(2)}(X)={}&
 \frac{\Tr(X)-\Tr(WX)/d}{d^2-1}I_{d^2}\\
 &+\frac{\Tr(WX)-\Tr(X)/d}{d^2-1}W.
\end{split}
 \label{eq:haar-second-explicit}
\end{equation}
For a pure state $\rho_\psi=\ket\psi\bra\psi$, both $\Tr(\rho_\psi^{\otimes2})$ and $\Tr(W\rho_\psi^{\otimes2})$ equal one. Substituting these values gives
\begin{equation}
 \E_\Haar[\rho_\psi^{\otimes2}]
 =\frac{I_{d^2}+W}{d(d+1)}.
 \label{eq:pure-second}
\end{equation}
This identity is useful for calculating average gate fidelity, subsystem purity, and classical shadow measurement channels \cite{Mele2024,Nielsen2002}.

Here, state designs reproduce Haar averages for tensor powers of pure states, while unitary designs reproduce the full twirling channel for arbitrary operators. Agreement for a particular set of states alone does not establish a unitary design.

Equation~\eqref{eq:pure-second} also gives a general formula for average gate fidelity. For a trace-preserving channel $\mathcal E(\rho)=\sum_j K_j\rho K_j^\dagger$, using $\Tr\big[(A\otimes B)W\big]=\Tr(AB)$ yields
\begin{equation}
 \overline F(\mathcal E)
 =\frac{d+\sum_j|\Tr(K_j)|^2}{d(d+1)}.
 \label{eq:kraus-fidelity}
\end{equation}
This formula reproduces the amplitude-damping result in Eq.~\eqref{eq:ad-average}. If the Kraus operators are known, the average fidelity can be calculated directly. Otherwise, a finite design allows experimental estimation without Haar-random sampling \cite{Nielsen2002,Dankert2009}.

\subsection{Sources of error in fidelity estimation}

Figure~\ref{fig:tutorial-fidelity}(b) illustrates the error from sampling input states using ideal expectation values. In experiments, additional errors arise from imperfect circuit operations and finite measurement shots.

Consider $K$ settings sampled independently from an ensemble $\mu$, with $N$ measurement shots per setting. Let $f_{\mathrm{id}}(U)$ be the ideal survival probability and $p(U)$ the probability obtained from the implemented circuit. We define the ideal ensemble average as $F_\mu^{\mathrm{id}}=\E_\mu[f_{\mathrm{id}}(U)]$ and the Haar average as $\overline F_\Haar=\E_\Haar[f_{\mathrm{id}}(U)]$. The design and implementation biases are
$b_{\mathrm{des}}=F_\mu^{\mathrm{id}}-\overline F_\Haar$ and
$b_{\mathrm{imp}}=\E_\mu[p(U)]-F_\mu^{\mathrm{id}}$.

Let $\widehat F$ be the average of all $KN$ binary measurement outcomes. Assuming independent settings and conditionally independent shots, the mean-squared error is
\begin{equation}
\begin{split}
 \E[(\widehat F-\overline F_\Haar)^2]
 ={}&(b_{\mathrm{des}}+b_{\mathrm{imp}})^2
 +\frac{\operatorname{Var}_\mu[p(U)]}{K}\\
 &+\frac{\E_\mu[p(U)(1-p(U))]}{KN}.
\end{split}
 \label{eq:mse-budget}
\end{equation}
The three terms represent the squared bias, variation between sampled settings, and finite-shot noise. Increasing $N$ reduces only the last term, while increasing $K$ reduces both statistical contributions. For an equally weighted design containing $J$ unitaries, measuring every setting with $N$ shots removes the error from sampling settings. The remaining shot variance is
$\sum_{j=1}^{J}p(U_j)[1-p(U_j)]/(J^2N)$.

Circuit depth introduces a trade-off between design accuracy and implementation errors. Suppose the design bias at depth $L$ satisfies
$|b_{\mathrm{des}}(L)|\leq C_{\mathrm{task}}\varepsilon(L)$.
If the circuit contains at most $G(L)$ imperfect gates, each with diamond-norm error bounded by $\eta$, a telescoping-channel bound gives
$|b_{\mathrm{imp}}(L)|\leq G(L)\eta$. Thus,
\begin{equation}
 |b_{\mathrm{des}}(L)+b_{\mathrm{imp}}(L)|
 \leq C_{\mathrm{task}}\varepsilon(L)+G(L)\eta.
 \label{eq:depth-tradeoff}
\end{equation}
This bound shows that deeper circuits can improve design accuracy while accumulating gate errors. It assumes that the implemented operations are described by quantum channels with bounded gate errors. State-preparation and measurement errors must be included separately if they are not covered by these bounds. The noise of the channel being characterized is already included in $f_{\mathrm{id}}(U)$ and should not be counted again as an implementation error.

\section{Randomized measurements and quantum tomography}\label{sec:tasks}

The second application is quantum state and
process reconstruction, as well as the estimation of
physical observables using randomized measurements.

\subsection{Quantum state reconstruction from randomized measurements}\label{qst}

Quantum state tomography (QST) aims to reconstruct an unknown quantum state from measurement outcomes. In randomized measurements, a unitary $U$ is applied to a state $\rho$, followed by a measurement in the computational basis $\{|b\rangle\}$. The probability of obtaining outcome $b$ is $p(b|U,\rho)=\bra b U\rho U^\dagger\ket b$. In the classical-shadow method, the state estimator is constructed as~\cite{HKP2020}
\begin{equation}
\begin{split}
 \widehat\rho&=\mathcal M^{-1}\left(U^\dagger\ket b\bra b U\right),\\
 \mathcal M(\rho)&=\E_U\left[\sum_b p(b|U,\rho)U^\dagger\ket b\bra b U\right].
\end{split}
 \label{eq:shadow}
\end{equation}
Here, $\mathcal M$ is the average measurement channel, and $\mathcal M^{-1}$ is its inverse on the relevant operator space. For a global unitary 2-design, $\mathcal M(\rho)=(\rho+I)/(d+1)$ for normalized states. This gives an unbiased estimator, $\E[\widehat\rho]=\rho$. The inverse is a mathematical reconstruction map rather than a physical quantum operation \cite{HKP2020}.

The measurement channel depends on second moments of $U$ because both the outcome probability and the rotated projector contain unitary factors. Third moments are sufficient to determine the variance of a linear estimator. The Clifford group is useful for global classical shadows because it forms an exact unitary 3-design \cite{Webb2016,Zhu2017}. In contrast, local Pauli measurements use a different reconstruction map and variance bounds, without requiring a global unitary design.

\subsection{Quantum process tomography}
\label{sec:qpt}

While QST aims to reconstruct an unknown quantum state,
quantum process tomography (QPT) aims to reconstruct an
unknown quantum channel $\mathcal{E}$.
This also differs from average gate fidelity estimation
discussed in Sec.~\ref{sec:tutorial}, which characterizes
a channel through a single scalar quantity.

The basic idea of QPT is to prepare a set of input states,
apply the unknown channel to each state, and reconstruct
the corresponding output states.
By linearity, the channel can be fully reconstructed if
the input states span the operator space.

Unitary designs provide a systematic way to construct
input state ensembles for QPT~\cite{Scott_2006}.
Consider an exact unitary 2-design acting on a fixed pure
state $\ket{\psi}$, yielding a state 2-design with
$\rho_U=U\ket{\psi}\bra{\psi}U^\dagger$.
For an arbitrary operator $X$, multiplying the second-moment
identity in Eq.~\eqref{eq:pure-second} by $X\otimes I$ and
taking the partial trace over the first subsystem gives
\begin{equation}
    X=d(d+1)\mathbb{E}_U
    \left[\operatorname{Tr}(X\rho_U)\rho_U\right]
    -\operatorname{Tr}(X)I.
    \label{eq:qpt_operator}
\end{equation}
Applying the channel $\mathcal{E}$ to both sides yields
\begin{equation}
    \begin{split}
        \mathcal{E}(X)
        ={}d(d+1)\mathbb{E}_U
        \left[\operatorname{Tr}(X\rho_U)
        \mathcal{E}(\rho_U)\right]
        -\operatorname{Tr}(X)\mathcal{E}(I),
    \end{split}
    \label{eq:qpt_channel}
\end{equation}
where $\mathcal{E}(I)=d\mathbb{E}_U[\mathcal{E}(\rho_U)]$
follows from the first-moment identity.
The channel is thus reconstructed from the output states
$\mathcal{E}(\rho_U)$ using the state reconstruction methods
described in Sec.~\ref{qst}.

This construction shows that a state 2-design provides
an informationally complete input ensemble for QPT~\cite{Scott_2006}.
Reconstructing the output states allows
us to determine the action of the channel on any input
state.

\subsection{Third moments determine estimator variance}

The variance of a classical-shadow estimator can be calculated using third moments of Haar-random states. For a Hermitian, traceless observable $O$, we define $\widehat o=\Tr(O\widehat\rho)$. The third moment of a Haar-random pure state is
\begin{equation}
 \E_\Haar[\rho_\psi^{\otimes3}]
 =\frac{\sum_{\pi\in S_3}P_\pi}{d(d+1)(d+2)},
 \label{eq:pure-third}
\end{equation}
where $S_3$ contains the six permutations of three copies. 
For global Haar sampling, the estimator of a traceless observable $O$ is $\hat o=(d+1)\langle\psi|O|\psi\rangle$, where $|\psi\rangle=U^\dagger|b\rangle$. The measurement outcome $b$ follows the Born probability $p(b|U,\rho)$. This probability introduces an additional factor involving the input state $\rho$ when averaging the squared estimator. Using the third-moment identity, we obtain
\begin{align}
 \E[\widehat o^{\,2}]
 &=\frac{d+1}{d+2}
 \left[\Tr(O^2)+2\Tr(\rho O^2)\right],
 \label{eq:shadow-second}\\
 \operatorname{Var}\widehat o
 &=\E[\widehat o^{\,2}]-[\Tr(\rho O)]^2.
 \label{eq:shadow-var}
\end{align}
Here, $\rho$ is the input state. These results show that second moments are sufficient for unbiased reconstruction, while third moments determine the estimator variance. A unitary 3-design, such as the Clifford group, reproduces both quantities exactly \cite{HKP2020}.

\subsection{Global and local measurement resources}

For global classical shadows, Eq.~\eqref{eq:shadow-second} gives $\E[\widehat o^{\,2}]\leq3\Tr(O^2)$. This bound is useful for observables with small Hilbert--Schmidt norm. However, for a Pauli observable, $\Tr(O^2)=d$, the bound increases with system size. Local Pauli measurements instead give a second moment of $3^w$ for a Pauli string containing $w$ nonidentity operators. Thus, the preferred measurement protocol depends on the observable. Any identity component of $O$ can be treated separately, since its expectation value is known exactly.

For $m$ observables, the number of shadow measurements scales
logarithmically with $m$ and inversely with the squared target
accuracy. It also depends on the shadow norm, which can increase
with system size \cite{HKP2020}.
Randomized measurements can also estimate nonlinear state
properties and detect entanglement, with statistical requirements
depending on the estimator \cite{Cieslinski2024}.

\begin{figure}[t]
\centering
\includegraphics[width=\linewidth]{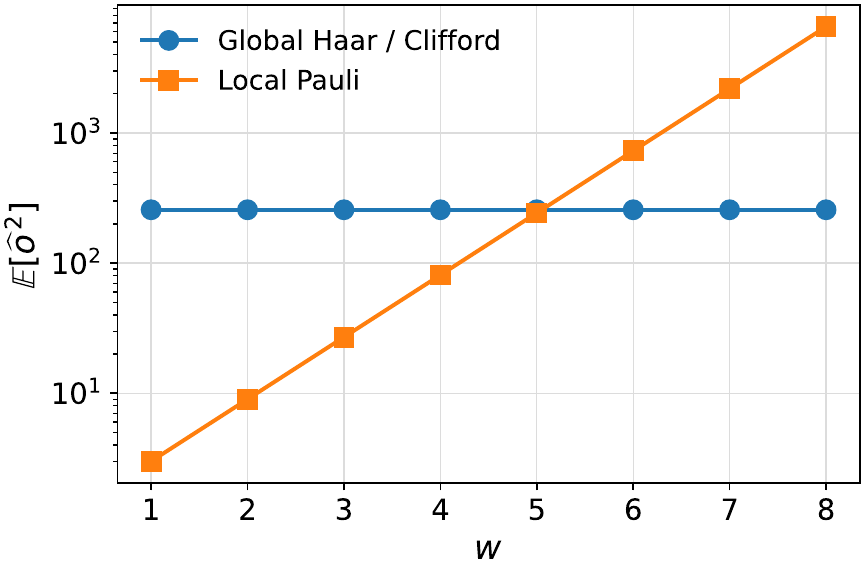}
\caption{Comparison of global and local classical-shadow measurements for $n=8$ qubits. For a Pauli string of weight $w$, the global Haar or Clifford estimator has second moment $d+1=257$, while local Pauli measurements give $3^w$. Both results are independent of the input state and assume ideal measurements.}
\label{fig:shadow-resources}
\end{figure}

Figure~\ref{fig:shadow-resources} compares global and local
randomized measurements for the same Pauli observable.
Consider a Pauli string $O$
satisfying $O^2=I$ and $\Tr(O)=0$, 
which gives $\Tr(O^2)=d$ and $\Tr(\rho O^2)=1$.
Equation~\eqref{eq:shadow-second} then gives
the second moment of the global
estimator as
\begin{equation}
    \mathbb{E}[\hat{o}^2]
    = \frac{d+1}{d+2}(d+2)
    = d+1,
\end{equation}
which is independent of the Pauli weight and input state.
For independent local Pauli
measurements, the probability of matching all $w$
Pauli operators is $3^{-w}$.
The estimator takes values $\pm 3^w$ upon matching
and zero otherwise, giving a second moment of
$3^{-w}(3^w)^2=3^w$.

For example, for $n=8$ qubits, $d=256$, thus the global second moment
is $257$.
Since both estimators are unbiased,
their variances are obtained by subtracting the same
quantity $\Tr(\rho O)^2$ from their second moments.
Comparing the variances is thus equivalent to comparing
$257$ and $3^w$.
As shown in Fig.~\ref{fig:shadow-resources},
local measurements have a smaller variance for $w\leq5$,
while global measurements have a smaller variance for
$w\geq6$.
This comparison considers a single observable under ideal
conditions and excludes circuit costs, noise, and
simultaneous estimation of multiple observables.

The measurement cost also depends on the circuit implementation. Local Pauli measurements require only single-qubit basis rotations, while global Clifford circuits can require entangling gates. At fixed statistical precision, the acquisition time depends on both the per-shot variance and the measurement time. Thus, a lower variance can be offset by longer circuits, while gate errors can introduce additional bias. The choice of measurement protocol should account for these effects and the observables of interest.

\section{Subsystem purity, scrambling, and quantum optimization}\label{sec:dynamics}

The third application includes subsystem purity, information scrambling,
and quantum optimization.
Unitary designs help characterize the statistical behavior of random quantum
circuits, including subsystem purity, operator correlations,
and gradient statistics.
However, agreement with Haar averages for a few observables
does not guarantee that the circuit ensemble forms a unitary
design.

\subsection{Mean and variance of subsystem purity}

Consider a quantum state $\rho$ and an observable $A$. For a fixed unitary $U$, the expectation value of $A$ is
\begin{equation}
 a(U)=\Tr(AU\rho U^\dagger).
\end{equation}
The ensemble mean $\E_{U\sim\mu}[a]$ depends on first-order unitary moments, so a unitary 1-design reproduces the Haar mean. The variance is $\operatorname{Var}_\mu a=\E_{U\sim\mu}[a^2]-(\E_{U\sim\mu}[a])^2$. Since it depends on second-order moments, a unitary 2-design reproduces the Haar variance.

For approximate designs, errors in these moments also affect the variance. For Hermitian $A$ and a normalized input state, we obtain
\begin{equation}
 |\operatorname{Var}_\mu a-\operatorname{Var}_\Haar a|
 \leq\norm A_\infty^2
 \big(\delta_\diamond^{(2)}+2\delta_\diamond^{(1)}\big),
 \label{eq:variance-transfer}
\end{equation}
where $\norm A_\infty$ is the operator norm of $A$, and $\delta_\diamond^{(t)}$ measures the difference between the approximate and Haar twirling channels in diamond norm. The first term bounds the error in the second moment, while the second accounts for the difference in the squared means. Thus, reproducing the Haar mean does not guarantee the same accuracy for its variance.

A similar relation between mean and variance is found in subsystem purity. Consider a bipartite quantum system $AB$ with Hilbert space $\mathcal H_A\otimes\mathcal H_B$, where $d_A$ and $d_B$ are the dimensions of subsystems $A$ and $B$. The purity of subsystem $A$ after applying a unitary $U$ is
\begin{equation}
 P_A(U)=\Tr\left[\bigl(\Tr_B(U\rho U^\dagger)\bigr)^2\right].
 \label{eq:purity}
\end{equation}
Here, $\Tr_B$ denotes the partial trace over subsystem $B$. The mean purity $\E_{U\sim\mu}[P_A(U)]$ depends on second-order unitary moments, while its variance depends on fourth-order moments. 
Using the swap identity
$\Tr(XY)=\Tr[(X\otimes Y)W]$, we obtain
$P_A(U)=\Tr[(U\rho U^\dagger)^{\otimes 2}
(W_A\otimes I_{BB'})]$,
where $W_A$ swaps two copies of subsystem $A$.
For a fixed pure input state $\rho$, averaging over
Haar-random unitaries on $AB$ gives the reference value
\begin{equation}
\begin{split}
 \E_{U\sim\Haar}[P_A(U)]
 &=\frac{\Tr[(I+W)
 (W_A\otimes I_{BB'})]}{d(d+1)}\\
 &=\frac{d_A d_B^2+d_A^2d_B}{d(d+1)}\\
 &=\frac{d_A+d_B}{d_A d_B+1}.
\end{split}
\label{eq:pagepurity}
\end{equation}
Here, we have used
Eq.~\eqref{eq:pure-second}, $d=d_A d_B$,
$W=W_A\otimes W_B$, $\Tr(W_A)=d_A$,
and $\Tr(W_B)=d_B$.

An exact unitary 2-design reproduces this Haar mean, while a unitary 4-design also reproduces the Haar variance. The two-qubit Clifford group provides an interesting example because it is an exact unitary 3-design but not a 4-design \cite{Webb2016,Zhu2017}.

\begin{figure*}[t]
\centering
\includegraphics[width=0.8\linewidth]{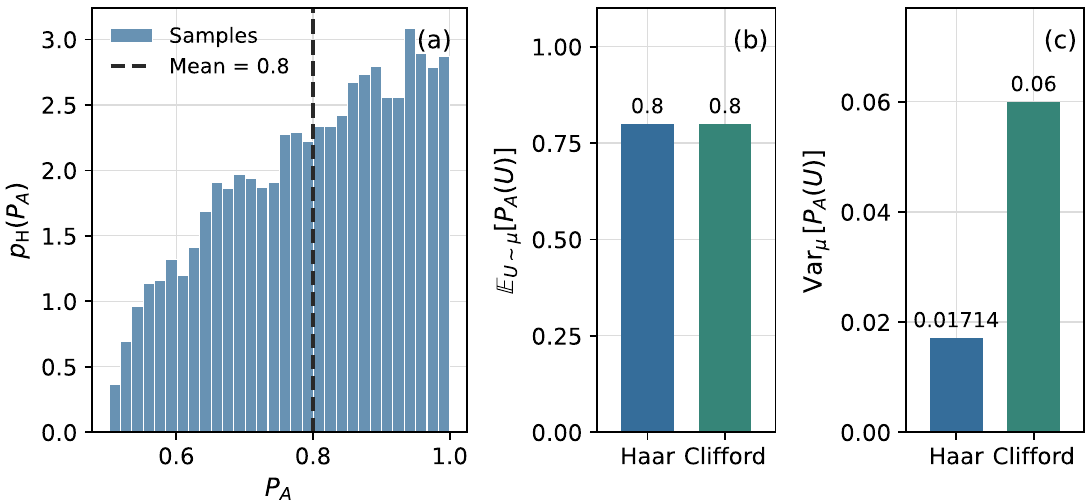}
\caption{Subsystem purity of two-qubit pure states. (a) Haar purity distribution $p_\Haar(P_A)$ from 12,000 random states. (b) Mean purity and (c) purity variance for Haar and Clifford ensembles. The Clifford ensemble contains 36 product states and 24 maximally entangled stabilizer states.}
\label{fig:purity-distribution}
\end{figure*}

For two-qubit pure states, the Haar purity distribution is $p_\Haar(P_A)=3\sqrt{2P_A-1}$ for $1/2\leq P_A\leq 1$. Its mean is $4/5=0.8$, and its variance is $3/175\approx0.01714$ as shown in Fig.~\ref{fig:purity-distribution} (a). In comparison, applying uniformly sampled two-qubit Clifford operations to $|00\rangle$ generates 60 distinct stabilizer states: 36 product states and 24 maximally entangled states~\cite{Howard2013}. Their subsystem purities are $P_A=1$ and $P_A=1/2$, respectively. Thus, the Clifford mean purity is
\begin{equation}
 \E_{\mathrm{Cl}}[P_A]
 =\frac{36}{60}(1)+\frac{24}{60}\left(\frac12\right)
 =0.8,
\end{equation}
which agrees with the Haar average. However, the Clifford purity variance is
\begin{equation}
 \operatorname{Var}_{\mathrm{Cl}}(P_A)
 =\frac{36}{60}(1-0.8)^2
 +\frac{24}{60}(0.5-0.8)^2
 =0.06.
\end{equation}
Figure~\ref{fig:purity-distribution} (b,c) compares the two ensembles. Although their mean purities are identical, the Clifford variance is 3.5 times the Haar value. This example shows that an exact unitary 3-design does not generally reproduce the Haar purity variance, even though it reproduces the mean purity exactly.

\subsection{Scrambling and out-of-time-order correlators}

Under entangling evolution, an initially local operator can spread across multiple qubits. This process is known as operator scrambling and can be studied using out-of-time-ordered correlators (OTOCs) \cite{Nahum2018}. For Hermitian unitary operators $W$ and $V$, we define $W_U=U^\dagger WU$. 
The OTOC is defined as the
four-point correlation function
$\Tr(\rho W_U V W_U V)$.
At infinite temperature, $\rho=I/d$, giving
\cite{Roberts2017}
\begin{equation}
 C_{W,V}(U)=\frac{1}{d}\Tr(W_U V W_U V).
 \label{eq:dynamics-otoc}
\end{equation}
Using $W_U^2=V^2=I$,
we obtain
\begin{equation}
 [W_U,V]^\dagger[W_U,V]
 =2I-VW_UVW_U-W_UVW_UV.
\end{equation}
Taking the trace of both sides and dividing by $2d$
gives
\begin{equation}
 \frac{1}{2d}\Tr([W_U,V]^\dagger[W_U,V])
 =1-\operatorname{Re}C_{W,V}(U).
\end{equation}
The correlator $C_{W,V}(U)$ equals $1$ when $W_U$ and $V$
commute and $-1$ when they anticommute.
Since it contains two factors of $U$ and two of
$U^\dagger$, a unitary 2-design reproduces its Haar
average for any fixed pair $W,V$.

For example, consider two qubits with $W=Z_1$, $V=Z_2$, and $U_\theta=\exp(-i\theta X_1X_2/2)$, where $X_j,Y_j,Z_j$ are Pauli operators acting on qubit $j$. The evolved operator is $W_{U_\theta}=\cos\theta\,Z_1+\sin\theta\,Y_1X_2$. The first term commutes with $Z_2$, while the second anticommutes with it. Using Pauli orthogonality, we obtain
\begin{equation}
 C_{Z_1,Z_2}(U_\theta)
 =\cos^2\theta-\sin^2\theta=\cos(2\theta).
 \label{eq:otoc-two-qubit}
\end{equation}

\begin{figure*}[t]
\centering
\includegraphics[width=0.8\linewidth]{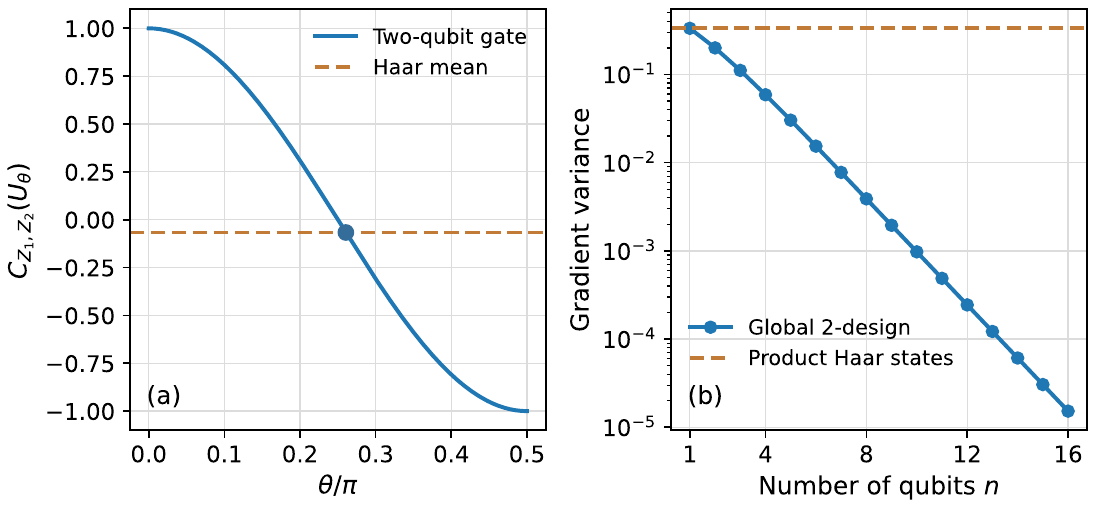}
\caption{Examples of unitary moments in quantum dynamics and optimization. (a) Two-qubit OTOC and its Haar average for $d=4$. The marker indicates an angle where the two values agree. (b) Gradient variance for a local cost with globally randomized or product-state inputs. Both panels show analytical results.}
\label{fig:dynamics-examples}
\end{figure*}

Figure~\ref{fig:dynamics-examples}(a) shows $C_{Z_1,Z_2}(U_\theta)$ as a function of $\theta/\pi$. For traceless Hermitian unitary probes $W$ and $V$, the Haar average is \cite{Roberts2017}
\begin{equation}
 \E_{U\sim\Haar}[C_{W,V}(U)]
 =-\frac{1}{d^2-1}.
\end{equation}
For two qubits, $d=4$, giving a Haar average of $-1/15$. The marked angle $\theta_*=\tfrac12\arccos(-1/15)$ satisfies $C_{Z_1,Z_2}(U_{\theta_*})=-1/15$.

However, matching this value does not establish a unitary design. For example, consider an $n$-qubit system in which $U_\theta$ acts only on the first two qubits. The remaining qubits are unchanged, and the OTOC remains
$C_{Z_1,Z_2}(U_\theta\otimes I_{\mathrm{extra}})=\cos(2\theta)$.
The Haar reference for the full system is $-1/(4^n-1)$. Choosing
$\theta_n=\tfrac12\arccos[-1/(4^n-1)]$
reproduces this Haar value even though the additional qubits remain unaffected. Thus, a single OTOC cannot certify global randomness. A complete set of ensemble-averaged generalized $2k$-point Pauli correlators determines the $k$-copy moment channel, while sums of their squared magnitudes give the frame potential up to normalization \cite{Roberts2017}.

\subsection{Variational optimization and gradient concentration}

In variational quantum algorithms, gradient-based optimizers use cost-function gradients to update circuit parameters \cite{Schuld2019}. Consider a parameterized gate $e^{-i\theta G}$ with Hermitian generator $G$ and an input state $\rho_U=U\rho_0 U^\dagger$. For a Hermitian observable $O$, the cost function is $L(\theta)=\Tr(Oe^{-i\theta G}\rho_U e^{i\theta G})$. Its gradient at $\theta=0$ is
\begin{equation}
 g(U)=\left.\frac{\partial L}{\partial\theta}\right|_{\theta=0}
     =\Tr(B\rho_U),\quad B=i[G,O].
 \label{eq:dynamics-gradient}
\end{equation}
Here, $B$ is Hermitian and traceless. Suppose $\rho_0$ is pure, $G$ and $O$ are fixed, and $U$ is sampled from the probability measure $\mu$ of an exact unitary 2-design. The first state moment gives $\E_{U\sim\mu}[g(U)]=\Tr(B)/d=0$. Using the second state moment in Eq.~\eqref{eq:pure-second}, the gradient variance under $\mu$ is
\begin{equation}
 \operatorname{Var}_\mu[g(U)]=\E_{U\sim\mu}[g(U)^2]
 =\frac{\Tr(B^2)}{d(d+1)}.
 \label{eq:dynamics-gradient-var}
\end{equation}
This result assumes that the random circuit prepares the state before the parameterized gate. In general variational circuits, random operations can appear on both sides of the gate, requiring additional assumptions on their distributions and correlations \cite{McClean2018}.

For example, consider $n$ qubits with $G=Y_1/2$ and $O=Z_1$. We obtain $B=-X_1$ and $\Tr(B^2)=d=2^n$. For a global unitary 2-design, the gradient variance is $\operatorname{Var}_\mu[g(U)]=1/(2^n+1)$, which decreases exponentially with $n$. Since the mean gradient is zero, Chebyshev's inequality gives
\begin{equation}
 \Pr_\mu(|g(U)|\geq\varepsilon)
 \leq\frac{1}{(2^n+1)\varepsilon^2}.
\end{equation}
Thus, the probability of obtaining a gradient larger
than a fixed threshold is bounded by a quantity that
decreases exponentially with system size, illustrating
a barren plateau \cite{McClean2018}.

In contrast, for a product of independently Haar-random single-qubit pure states, the gradient depends only on the first qubit and has variance $1/3$ for any $n$, as follows from Eq.~\eqref{eq:sphere-moments}. Figure~\ref{fig:dynamics-examples}(b) compares these results for the same local cost. This example illustrates the effect of global and local randomization on gradient concentration and its connection to ansatz expressibility \cite{Holmes2022}.

Beyond the degree of randomness illustrated in this
example, gradient concentration also depends on
cost-function locality \cite{Cerezo2021},
entanglement \cite{Marrero2021}, and circuit noise
\cite{Wang2021}.
For deep parameterized quantum circuits,
the analysis of gradient concentration can be extended
from unitary designs to ensembles associated with
dynamical Lie algebras \cite{Ragone2024}.

\section{Construction and certification of unitary designs}
\label{sec:construction}

The previous sections identify the design orders required for different quantum tasks. We now discuss the construction of unitary designs and the measures used to evaluate their accuracy. We first introduce approximation errors and certification methods, then compare Clifford groups, local random circuits, and structured constructions.

\subsection{Approximation and operational meaning}

An approximate unitary design reproduces Haar moments with a controlled error. Three common definitions are
\begin{align}
 \delta_{\rm op}^{(t)}&=\norm{M_\mu^{(t)}-M_\Haar^{(t)}}_\infty,\label{eq:op}\\
 \delta_\diamond^{(t)}&=\norm{\Phi_\mu^{(t)}-\Phi_\Haar^{(t)}}_\diamond,\label{eq:diamond}\\
 (1-\varepsilon)\Phi_\Haar^{(t)}&\preceq\Phi_\mu^{(t)}\preceq(1+\varepsilon)\Phi_\Haar^{(t)}.\label{eq:relative}
\end{align}
Here, $\Phi_1\preceq\Phi_2$ means that $\Phi_2-\Phi_1$ is completely positive. The operator-norm error in Eq.~\eqref{eq:op} is useful for spectral analysis, while the diamond-norm error in Eq.~\eqref{eq:diamond} measures the distinguishability of the twirling channels, including ancillary systems. The relative-error condition in Eq.~\eqref{eq:relative} is stronger than an additive diamond-norm bound at the same error tolerance.

These measures provide different guarantees and should be distinguished when comparing design constructions. Operational guarantees for sequential experiments also depend on the allowed queries. Here, we consider experiments with up to $t$ forward uses of $U$, without assuming access to $U^\dagger$ or controlled-unitary operations \cite{Schuster2024,Cui2025}.

\subsection{Frame potentials and finite-dimensional corrections}

The unitary frame potential provides another measure of design accuracy. It is defined as
\begin{equation}
 F_t(\mu)=\E_{U,V\sim\mu}\left[|\Tr(U^\dagger V)|^{2t}\right],
 \label{eq:frame}
\end{equation}
where $U$ and $V$ are sampled independently. The frame potential is related to the Haar moment operator through
\begin{equation}
 F_t(\mu)-F_t(\Haar)
 =\norm{M_\mu^{(t)}-M_\Haar^{(t)}}_{\mathrm{HS}}^{2}\geq0,
 \label{eq:excess}
\end{equation}
where $\norm{A}_{\mathrm{HS}}=\sqrt{\Tr(A^\dagger A)}$ is the Hilbert--Schmidt norm. An exact unitary $t$-design minimizes the frame potential \cite{Gross2007}.
Applying Schur-Weyl duality
and character orthogonality to
Eq.~\eqref{eq:frame} gives \cite{Stanley2007}
\begin{equation}
 F_t(\Haar)
 =\E_{U\sim\Haar}[|\Tr(U)|^{2t}]
 =\sum_{\substack{\lambda\vdash t\\\ell(\lambda)\leq d}}
 (f^\lambda)^2,
 \label{eq:haarframe}
\end{equation}
where $\lambda\vdash t$ denotes a partition of $t$
into positive integers, $\ell(\lambda)$ is the number
of parts, and $f^\lambda$ is the dimension of the
irreducible representation of the
symmetric group $S_t$ associated with $\lambda$.
For $d\geq t$, all partitions are included, giving
$F_t(\Haar)=\sum_{\lambda\vdash t}(f^\lambda)^2=t!$.
For a single qubit, the Haar frame potentials at
$t=1,2,3,4$ are $1,2,5,14$, respectively.

Although the frame potential characterizes exact designs, a small excess does not guarantee a small operational error. For an input dimension $D=d^t$, we have
\begin{equation}
 \delta_\diamond^{(t)}\leq D\,\delta_{\rm op}^{(t)}
 \leq d^t\sqrt{F_t(\mu)-F_t(\Haar)}.
 \label{eq:conversion}
\end{equation}
Here, $D=d^t$ is the Hilbert-space dimension of $t$ copies. The first inequality follows from the relation between the diamond norm and the induced Hilbert--Schmidt norm of a linear map. The second follows from $\norm{A}_\infty\leq\norm{A}_{\mathrm{HS}}$ and Eq.~\eqref{eq:excess}. For $n$ qubits, the factor $d^t=2^{nt}$ can make this bound loose. A task-specific estimate can provide a tighter bound without this worst-case conversion.

For example, consider
$g(U)=\Tr(B\,U^{\otimes t}R(U^\dagger)^{\otimes t})$,
where $R$ is a normalized input state and $B$ is a
task-dependent operator.
Trace-norm duality gives
\begin{equation}
\begin{split}
 |\E_\mu[g]-\E_\Haar[g]|
 &=
 \left|\Tr\left[B
 (\Phi_\mu^{(t)}-\Phi_\Haar^{(t)})(R)
 \right]\right|\\
 &\leq
 \norm{B}_\infty
 \norm{(\Phi_\mu^{(t)}
 -\Phi_\Haar^{(t)})(R)}_1\\
 &\leq\norm{B}_\infty\,\delta_\diamond^{(t)}.
\end{split}
\label{eq:taskbound}
\end{equation}
The last inequality follows from
Eq.~\eqref{eq:diamond} and $\norm{R}_1=1$.
For mean subsystem purity, $B$ is a subsystem-swap
operator with norm one.
Other tasks, such as state reconstruction, can involve
maps that amplify the relevant operator norm and
increase the estimation error.

\subsection{Exact Clifford ensembles and random circuits}

The multiqubit Clifford group forms an exact unitary 3-design. However, additional invariants prevent it from reproducing fourth-order Haar moments \cite{Webb2016,Zhu2017,ZhuClifford4}. Higher design orders can be achieved approximately using local random circuits, where convergence toward Haar moments is governed by spectral gaps \cite{BHH2016,Haferkamp2022}.

\subsection{Spectral gaps and convergence to Haar moments}

The spectral gap determines the rate at which random circuits approach their limiting moments. Consider a connected interaction graph with $m$ edges. At each step, the circuit selects one edge uniformly and applies an independently sampled Haar-random two-site gate. Let $P_e^{(t)}$ denote the local moment projector on edge $e$. The moment operator for one step is \cite{BHH2016}
\begin{equation}
 M_{\rm step}^{(t)}=I-\frac{H_t}{m},\quad
 H_t=\sum_e(I-P_e^{(t)}).
 \label{eq:moment-hamiltonian}
\end{equation}
Here, $H_t$ is a positive, frustration-free operator whose kernel is the intersection of the local invariant spaces. For this connected circuit with unrestricted two-site Haar gates, the kernel equals the global Haar invariant space. Let $\Delta_t$ be the smallest positive eigenvalue of $H_t$.

After $L$ independent steps, the moment error satisfies
\begin{equation}
 \norm{(M_{\rm step}^{(t)})^L-M_\Haar^{(t)}}_\infty
 \leq(1-\Delta_t/m)^L\leq e^{-L\Delta_t/m}.
 \label{eq:gap-decay}
\end{equation}
Here, $L$ counts sequential two-site gate applications. Combining this result with Eq.~\eqref{eq:conversion}, choosing
\begin{equation}
 L\geq\frac{m}{\Delta_t}
 \left[t\log d+\log(1/\varepsilon)\right]
 \label{eq:gap-mixing}
\end{equation}
is sufficient to achieve additive diamond error at most $\varepsilon$. A larger spectral gap gives faster convergence, while the conversion to the diamond norm introduces a dimension-dependent factor. Task-specific bounds can reduce this factor. Parallel brickwork circuits require a separate analysis because their moment operators involve products of projectors rather than the average in Eq.~\eqref{eq:moment-hamiltonian} \cite{BHH2016,Haferkamp2022}.

These convergence bounds require the limiting invariant space to coincide with the Haar invariant space. If a normalized vector $v$ satisfies $M_{\rm step}^{(t)}v=v$ and $M_\Haar^{(t)}v=0$, the moment error remains at least one for any depth. Thus, increasing circuit depth cannot remove additional invariants. The fourth-order invariant of the Clifford group provides an example of this limitation.

\subsection{Structured ensembles and recent shallow constructions}

Structured ensembles use permutations, phases, and overlapping blocks to reduce circuit depth or gate count \cite{Chen2024,Schuster2024,Cui2025,Liu2026}. In particular, gluing constructions use overlapping patches to establish moment agreement across larger systems \cite{Schuster2024}. Table~\ref{tab:constructions} compares representative bounds and their requirements.

\begin{table*}[t]
\centering\small
\caption{Representative bounds for approximate unitary $t$-designs. Here $n$ is the number of qubits and $\varepsilon$ is the approximation error. The bounds follow the assumptions and error definitions of the cited works. Circuit depth and gate count are distinguished.}
\label{tab:constructions}
\setlength{\tabcolsep}{6pt}
\begin{tabular}{@{}p{.17\linewidth}p{.30\linewidth}p{.47\linewidth}@{}}
\toprule
Construction & Representative scaling & Conditions and resources \\
\midrule

BHH \cite{BHH2016}
& Depth $O(nt^{10.5})$
& 1D brickwork circuits; fixed-accuracy scaling \\

Haferkamp \cite{Haferkamp2022}
& Depth $O\left(t^{4+o(1)}[nt+\log(1/\varepsilon)]\right)$
& 1D brickwork circuits; theorem-specific parameter regime \\

Chen et al.\ \cite{Chen2024}
& Gate count $\widetilde O(t\,\mathrm{poly}(n))$
& Random permutations and phases; additive diamond error \\

Schuster et al.\ \cite{Schuster2024}
& Depth $O(\log(n/\varepsilon)t\,\mathrm{polylog}(t))$
& 1D circuits; no ancillas; relative error \\

Cui et al.\ \cite{Cui2025}
& Depth $O(\log t\,\log\log(nt/\varepsilon))$
& Long-range gates; $\widetilde O(nt)$ ancillas; measurable error \\

Liu--Helsen \cite{Liu2026}
& Depth $O(\log(n/\varepsilon)+t\log t)$
& 1D; no ancillas; relative error; $t=O(n)$; $O(nt\log t)$ $T$ gates; preprint \\

\bottomrule
\end{tabular}
\end{table*}

The bounds in Table~\ref{tab:constructions} describe different circuit architectures and approximation guarantees. In particular, the shallow construction of Cui et al.\ uses long-range gates and ancilla qubits, while the constructions of Schuster et al.\ and Liu--Helsen use one-dimensional circuits without ancillas. Moreover, additive diamond, measurable, and relative errors provide different guarantees. Thus, circuit depth alone is insufficient to compare their practical costs. Gate count, connectivity, ancilla requirements, and the desired accuracy must also be considered.

Additional invariants can limit shallow group designs for Clifford, orthogonal, symplectic, and matchgate ensembles. Some obstructions in one-dimensional circuits remain even when gates outside the target group are allowed \cite{Grevink2025,West2025,West2026}.

\subsection{Limits of frame-potential certification}

The frame potential provides an exact criterion for unitary designs, but estimating it from finite samples introduces statistical and computational challenges. Consider $K\geq2$ independently sampled unitaries from an ensemble $\mu$. Averaging over all $K^2$ pairs includes $K$ diagonal terms equal to $d^{2t}$. The expectation of this estimator is
\begin{equation}
 \E[\widehat F_{t,\rm all}]
 =F_t(\mu)+\frac{d^{2t}-F_t(\mu)}{K}.
 \label{eq:frame-bias}
\end{equation}
The bias can be removed by excluding diagonal terms:
\begin{equation}
 \widehat F_{t,\rm off}
 =\frac{1}{K(K-1)}\sum_{i\ne j}
 |\Tr(U_i^\dagger U_j)|^{2t}.
 \label{eq:frame-ustat}
\end{equation}
This estimator is unbiased for $F_t(\mu)$. However, the $K(K-1)$ pairs are formed from only $K$ independently sampled unitaries. Their statistical correlations depend on the ensemble, so the estimation uncertainty cannot generally be calculated by treating all pairs as independent.

An unbiased estimate alone does not certify an approximate design. The uncertainty must be small enough to bound the excess frame potential. From Eq.~\eqref{eq:conversion}, a sufficient condition for diamond error at most $\varepsilon$ is
$F_t(\mu)-F_t(\Haar)\leq\varepsilon^2/d^{2t}$.
This condition can require high precision as the system size or design order increases. Moreover, evaluating the frame potential requires access to the overlaps $\Tr(U_i^\dagger U_j)$, which can be costly to obtain experimentally. General computational complexity results also show that certifying unitary design properties can be difficult \cite{Nakata2025}.

\subsection{Practical guidelines for selecting unitary designs}

The practical selection of unitary designs involves three steps:
identifying the required moments, choosing a construction,
and evaluating its accuracy and resource costs.
Table~\ref{tab:tasks} provides sufficient design orders for different tasks,
while Table~\ref{tab:constructions} summarizes available constructions and their
resource requirements.

For example, consider estimating the Haar variance of subsystem
purity for an $n$-qubit system initialized in a fixed pure state.
Table~\ref{tab:tasks} indicates that a unitary 4-design is sufficient
for this task. We can construct an approximate 4-design
using local random circuits.
For a given interaction graph and target 
error $\varepsilon$, Eq.~\eqref{eq:gap-mixing} provides a sufficient
circuit length when the spectral gap is known.
The construction can be selected from Table~\ref{tab:constructions}
by considering gate connectivity, circuit depth,
gate count, and ancilla requirements.
The final estimation accuracy also depends on gate noise
and the number of measurement samples.

\section{Conclusions}\label{sec:conclusion}

This review shows that the choice of a unitary design
depends on the quantity being estimated.
Second moments are sufficient for average gate fidelity,
global classical-shadow measurement channels, mean
subsystem purity, mean four-point OTOCs,
and the construction of
informationally complete input ensembles for QPT.
Higher moments are required for certain statistical
quantities, including third moments for classical-shadow
estimator variance and fourth moments for subsystem
purity variance.
Our variational example also shows that global
randomization can suppress gradient variance
exponentially with the number of qubits, even for
a local cost.

For approximate designs, practical accuracy depends on circuit depth, gate errors, and finite measurement shots. The frame potential provides an exact criterion for unitary designs, but its experimental certification depends on the available measurements and required precision. Open questions include improving circuit-depth bounds at high design orders and developing efficient certification methods \cite{Cui2025,Liu2026,Nakata2025}. The error budget in Eq.~\eqref{eq:mse-budget} further suggests optimizing circuit depth and measurement shots together.

\section*{Data and Code Availability}
The data and Python scripts supporting the results of this study are available from the corresponding author upon reasonable request.

\section*{Funding}
This paper was supported by the Tohoku Initiative for Fostering Global Researchers for Interdisciplinary Sciences (TI-FRIS) of MEXT’s Strategic Professional Development Program for Young Researchers.

\bibliography{references}
\end{document}